\RequirePackage{fix-cm}

\documentclass[5p,sort&compress,nopreprintline]{elsarticle}

\usepackage[utf8]{inputenc}
\usepackage{textcomp}
\usepackage{graphicx}
\usepackage{amsmath,amssymb}
\usepackage{booktabs}
\usepackage{multirow}
\usepackage{siunitx}
\usepackage[dvipsnames]{xcolor}
\usepackage{microtype}
\usepackage{flushend}
\usepackage{xurl}
\usepackage[hidelinks]{hyperref}

\date{}
\hypersetup{
  pdftitle={Aluminium, slip planarity, and notch fatigue performance in Ti alloys},
  pdfauthor={Oscar J.P. Langdon; Zachary T. Kloenne; Orán Magan; Shelly Conroy; Jack Donoghue; Chris Collins; Rebecca Sandala; Nigel Martin; Kate Fox; David Dye}
}

\begin{document}
\begin{frontmatter}
\title{Aluminium, slip planarity, and notch fatigue performance in Ti alloys}

\author[IC]{Oscar J.P. Langdon}
\author[IC]{Zachary~T.~Kloenne\corref{cor1}}
\ead{z.kloenne@imperial.ac.uk}
\author[IC]{Or\'an Magan}
\author[IC]{Shelly Conroy}
\author[UM]{Jack Donoghue}
\author[RR]{Chris Collins}
\author[RR]{Rebecca~Sandala}
\author[RR]{Nigel Martin}
\author[RR]{Kate Fox}
\author[IC]{David Dye}

\address[IC]{Department of Materials, Royal School of Mines, Imperial College London, Prince Consort Road, London, SW7 2BP, UK}
\address[UM]{Department of Materials, Nancy Rothwell Building, The University of Manchester, Oxford Road, Manchester, M13 9PL, UK}
\address[RR]{Rolls-Royce plc, PO Box 32, Moor Lane, Derby, DE24 8BJ, UK}

\cortext[cor1]{Corresponding author.}

\begin{abstract}
Most jet engine titanium contains sufficient Al (6 wt.\% or more) that slip planarity resulting from ordering and/or Ti$_3$Al precipitation is of concern for fatigue performance. Here, the notched ($K_t=1.92$) mid-R (0.5) high cycle fatigue performance of Ti-407 (containing 0.85\% Al) is found to be superior to that of Ti-6Al-4V despite its much lower yield strength. That is, the net section strength at $10^6$ cyclic life is \SI{460}{\mega\pascal}, 70\% of the yield stress of \SI{640}{\mega\pascal}, compared to \SI{375}{\mega\pascal} in Ti-64, 40\% of the yield stress of \SI{970}{\mega\pascal}, for roughly equivalent bimodal microstructures and large forging type macrozone distributions.  The dislocation mechanisms observed in both tensile tests and from the subsurface initiating facets show that Ti-64 is subject to strongly planar slip, giving rise to slip steps at the surface in tensile tests, whereas slip in Ti-407 is more homogeneous. It is also shown convincingly using 3D serial sectioning in EBSD, that the initiating facet comes from a soft, inclined grain in a macrozone poorly oriented for prism $\langle a \rangle$ slip.
\end{abstract}

\end{frontmatter}

\section{Introduction}
In 1970 \citet{rosenberg1970titanium-429} demonstrated that beyond a threshold level of Al$_{\mathrm{eq}}$ a nanoscale ordered version of the \emph{hcp} $\alpha$-Ti phase, $\alpha_2$ Ti$_3$Al, can form and that this can compromise the ``creep stability'' of an alloy.  At the same time \citet{blackburn1969metallurgical} showed that dislocations, which are therefore partial dislocations in the ordered phase, travel in pairs when large $\alpha_2$ precipitates   are formed by ageing, and that this reduces their ability to cross-slip, giving rise to slip planarisation. \citet{brandes2010influence-d07} then showed that suppressing the formation of $\alpha_2$ in Ti-7-Al (a model alloy simulating the $\alpha$ phase of common $\alpha+\beta$ alloys) by quenching produced superior dwell fatigue and creep performance.

Ti-64 accounts for the vast majority of Ti alloy used and subjected to aerospace mechanical integrity requirements, and the majority of other $\alpha+\beta$ Ti alloys in commercial use such as Ti-6246, Ti-6242, Ti-834, Ti-17, Ti-811 also contain at least 6 wt.\% Al and are therefore vulnerable to $\alpha_2$ formation and hence, planar slip. However, there are $\alpha+\beta$ alloys containing reduced Al levels, such as Ti-407 (nominal composition Ti-0.85Al-4V-0.25Fe-0.25Si-0.15O, wt.\%) and Ti-3.5Al-2V.

Several studies on the formation kinetics of $\alpha_2$ (or regions of short range order)~\citep{dichtl2020element-f, radecka2016precipitation-56b} and their influence on the dislocation character under deformation have been conducted, from which we conclude that heat treatments and alloy compositions that promote the formation and growth of $\alpha_2$ will exhibit planarised dislocations~\citep{worsnop2022influence-249,radecka2016formation-e64,dear2021mechanisms-206,zhang2019direct-33f}. It has been suggested that this is detrimental to fatigue performance because dislocation pile-ups impinging on grain boundaries can then lead to stress concentrations, leading to fatigue crack initiation in an adjacent grain poorly oriented for slip.

With the advent of electron backscatter diffraction, it has further become clear that most titanium product exhibits macrozones~\citep{germain2008texture-844}, that is, regions of commonly oriented $\alpha$ grains inherited from the colonies grown from the relatively large $\beta$ grains during processing. These can act as large `effective structural units'~\cite{rugg2007effective-729}, allowing for long slip pile-ups.

Although ordering can be suppressed in laboratory-scale specimens by quenching, it is not possible to achieve these cooling rates through thick sections of material required to forge discs, which has been calculated at a maximum of \qty[per-mode = symbol]{65}{\degreeCelsius\per\minute} for billets of diameter, $d\geq \qty{200}{\milli\metre}$ \citep{8th1996titanium-24f-new}.  Most Ti components are subjected to vacuum heat treatments which also involve low cooling rates, even if they are thin in section.

Therefore it is interesting to ask if fatigue performance could be improved by reducing Al content. A confounding factor to such a study will tend to be the effect of Al on yielding, \emph{i.e.} the onset of slip.  Recent topical interest has focussed on dwell fatigue, but another loading scenario of interest is notch high cycle fatigue (NHCF), as occurs around notches due to service damage, machining defects or around geometric features such as loading slots; \citet{gao2025high-r-f53} showed that if stress was concentrated on a macrozone (by notching with K$_{\mathrm{t}}$ = 1.92) in Ti-64, fatigue life could be reduced by an order of magnitude.

Tolerance to fatigue crack initiation in parts subjected to HCF loading, such as  aerothermal flutter ($f \geq \qty{50}{\hertz}$) is of special interest, as once a crack is initiated, propagation to failure is extremely rapid \citep{ritchie1999high-cycle-102}. Notch-shaped stress concentrators such as blade slots are commonly found in components such as aero-engine disks, and failure in these components cannot be tolerated. Initiating facets in HCF test samples have typically been characterised by cracking along basal planes with high critical resolved shear stresses \citep{pilchak2009crystallography-dec}, contrasting with the well known dwell-type faceting, characterised by flat, featureless facets on the basal plane of a `hard' grain oriented poorly for slip \citep{bache2003review-a47}.

Subsurface fatigue crack initiation and growth has been well characterised \citep{chapman2015characterisation-f73}, and, particularly relevant to the present study in Ti-64 mid-R HCF samples fields of macroscopically flat, highly inclined facets are observed around the initiating facet and macrozone at short crack lengths~\cite{bantounas2009effect-947}, which then transition to striated fatigue crack growth. It has been further suggested that facets are formed by sequential nucleation and coalescence \citep{liu2016faceted-b9d}, or that rapid initiation of facets in a common region (\emph{i.e.}, within a macrozone) \citep{yoshinaka2023characterization-443} precede long crack growth.

In the present study, we therefore examine the effect of Al content on notched high cycle fatigue performance, as a fraction of yield stress. We compare the performance of Ti-64 to Ti-407 in a bimodal, large macrozone microstructure. The hypothesis examined is that the lower aluminium content (0.85 wt$.\%$ Al) will give rise to a change in slip character (wavy vs. planar) and that this will correlate to improved fatigue performance. Notched high cycle fatigue samples are tested and the resulting fracture surfaces and initiating regions examined using EBSD, 3D-EBSD and (S)TEM.

\section{Materials and experimental procedure}

The Ti-64 and Ti-407 samples investigated in this study were machined from large forgings produced by $\alpha+\beta$ working and heat treatment. Threaded grip, flat-gauged notch fatigue samples were designed following \citet{pilkey2023petersons-3c5} with an elastic stress intensification factor at the root of $K_t=1.92$. M12$\times1.25$ double notched threaded samples were used with a $3\times$\SI{30}{\milli\meter} gauge section and \SI{1.93}{\milli\meter} notch radius and an as-machined surface finish. Fatigue testing was carried out on an Amsler Vibrophore with a \SI{20}{\kilo\newton} dynamometer in load control at room temperature at \SI{80}{\hertz} across a range of load ratios. Nicholas' \cite{Nicholas2006} staircase methodology was used to find the lowest stress at which a life of less than $10^7$ cycles was obtained. Again, following \citet{Nicholas2006}, a $10^7$ cycle fatigue strength was interpolated from the fraction of life obtained in the last step. Fresh samples without prior steps were also examined.

For microstructural characterisation, EBSD was carried out on a Tescan CLARA using an Oxford Instruments Symmetry detector. Collection of microstructural data was performed on grip sections of fatigue samples of the respective alloys to provide insight into the relative crystallographic textures present in each sample. Quantitive tilt fractography (QTF) was performed to determine the inclination of the initiating facet normal with the remote loading axis, following the method employed by \citep{pilchak2009crystallography-dec, sinha2017quantitative-0fd, bantounas2009effect-947}. Then, the crystallography of the initiating facets were assessed by tilting such that they were at an effective \ang{70} tilt to the incident electron beam.

Specimens for scanning\,/\,transmission electron microscopy (S/TEM) were prepared using a TFS Helios 5 CX DualBeam100 system equipped with an Omniprobe. Samples were milled at 30 kV, with decreasing currents. A final polishing step at 5 kV was done to remove any remanent damage induced at 30 kV. Diffraction contrast experiments were performed using a Jeol 2100F and ThermoFisher Talos microscope; both microscopes were operated at 200 kV using a field emission gun. A combination of on-zone and 2-beam imaging were done using annular detectors, with the contrast mechanisms controlled by affecting the collection angles, i.e. different camera lengths or different detector positions.

In addition, S/TEM was performed to examine the dislocations found during tensile deformation, for which sub-size tensile samples were used. These were obtained by wire EDM and the gauge sections then polished to a 4000 grit finish, followed by an electropolish on the gauge section by submersion in a mixture of Perchloric Acid and Methanol in a 1:9 ratio at \SI{-40}{\degreeCelsius}, at \SI{30}{\volt} and a controlled current of \SI{40}{\milli\ampere}. Samples were then tested using a \SI{10}{\kilo\newton} Instron testing machine. EBSD analysis was then used to select grains in specified orientations for FIB lift-out and S/TEM analysis as above.

The volume for 3D-EBSD was both prepared and serially sectioned using a ThermoFisher Scientific Helios 5 fs laser Xe Plasma FIB (L-PFIB) system equipped with an Oxford Instruments Symmetry EBSD detector. The region of interest was identified after the fatigue test \textbf{(Fig.~\ref{QTF}a)}  and protected with ion beam deposited platinum. The surrounding material was rapidly milled away using the fs-laser with a wavelength of \qty{515}{\nano\meter}, a pulse energy of \qty{24}{\micro\joule}, applied for around \qty{300}{\femto\second} at a repetition rate of \qty{30}{\kilo\hertz}. The laser was rastered with a constant dwell time of \qty{2}{\milli\second} per pixel with a pixel spacing of \qty{8}{\micro\meter}. Material was removed with the laser up to ~\qty{10}{\micro\meter} from the region of interest and then final dimensions of $\approx\qtyproduct{250 x 200 x 200}{\micro\metre}$ were achieved by FIB milling at \qty{30}{\kilo\volt} and \qty{1}{\micro\ampere}.

The sample was excised by micro-manipulator and attached by FIB to a TEM grid mounted on a ground-down SEM stub, with the volume overhanging the edge to ensure the EBSD signal exit the surface unoccluded. The sample was subsequently mounted onto a sample holder pre-tilted at \qty{56}{\degree} to enable a combination of L-PFIB stage tilts and rotations to achieve the angles required for laser slicing, PFIB polishing, and EBSD without remounting.

\begin{figure}[t!]
    \centering\includegraphics[height=194mm]{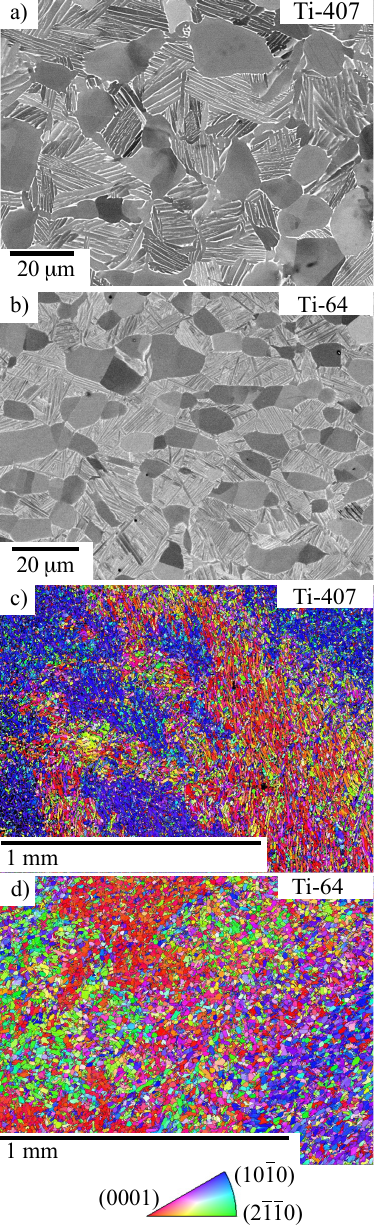}
    \caption{BSE images of Ti-407 and Ti-64 shown in (a) and (b), respectively, exemplifying a bimodal microstructure in each alloy. The texture and presence of macrozones are shown in the IPF maps in (c) and (d) for Ti-407 and Ti-64, respectively. The IPF maps are viewed parallel to the \textbf{z} (loading) direction.}
    \label{Microstructure}
\end{figure}

The stage was tilted so that the (initially) curved face (the surface facing ``out" of the notch) of the isolated volume was \qty{70}{\degree} to the electron beam for EBSD mapping. The EBSD was acquired at \qty{30}{\kilo\volt} and \qty{52}{\nano\ampere}. The EBSD maps were collected with a step size of \qty{250}{\nano\metre} to match the slice thickness of the serial sectioning to give a cube voxel. Upon collection of the data, the PFIB was used to cut away \qty{250}{\nano\metre} of the block from the front face using a beam of \qty{30}{\kilo\volt} and \qty{200}{\nano\ampere}. The analysis and slicing steps were repeated until \qty{127}{\micro\meter} of depth had been cut away and imaged, capturing the initiation region satisfactorily. Each cycle took $\approx\qty{14}{\minute}$. The total experiment, of 510 slices, took roughly 118 h. All EBSD patterns were indexed in AZtec 6.1, and the slices were compiled and visualised as a 3D solid volume in ParaView. The final, reconstructed 3D EBSD data set collected is visible in \textbf{Fig.~\ref{fig:3DEBSD}c/d}.

\section{Results and Discussion}
\begin{figure}[t!]
    \centering\includegraphics[width=0.8\columnwidth]{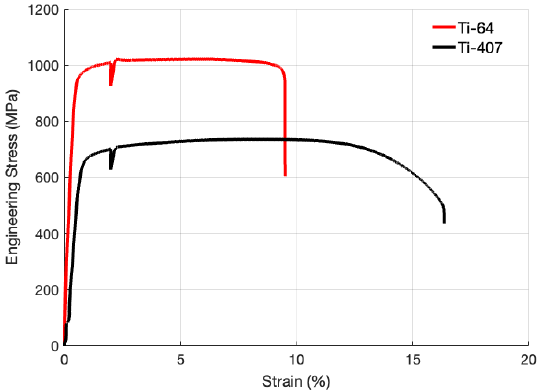}
    \caption{Tensile curve for the alloys and conditions examined.}
    \label{tensile}
\end{figure}

The Ti-64 and Ti-407 samples investigated were machined from large forgings produced by $\alpha+\beta$ working. The microstructures and tensile behaviour are presented in \textbf{Table \ref{tab:properties}} and \textbf{Figs.~\ref{Microstructure} and~\ref{tensile}}. Both possessed a bimodal microstructure, with equiaxed $\alpha_p$ grains surrounded by lamellar secondary $\alpha_s$ that transformed from the $\beta$ upon cooling. Quantification through image segmentation analysis revealed $\alpha_p$ fractions of $41\%$ \& $32.8\%$ for Ti-407 and Ti-64, respectively, and $\alpha_p$ sizes of \SI{7}{\micro\meter} \& \SI{14}{\micro\meter} (equivalent circle diameter). That is, the microstructures are broadly equivalent in type, albeit that the Ti-407 probably derives slightly more $\alpha_p$ strength from grain size, helping compensate for its lower solid solution strengthening from the Al and O content. It can also be noted that the Ti-64 possessed a finer secondary $\alpha_s$ lath size, which is important for overall yield strength. The average size and volume fraction of $\alpha_p$ was determined by the measurement of 790 individual grains in Ti-407 and 405 in Ti-64. The microstructures shown in \textbf{Fig.~\ref{Microstructure}} should be considered in that context.

\begin{table}[b!]
    \caption{Primary alpha fraction, size (equivalent circle diameter) and yield strengths of the bimodal microstructure alloys examined.}
    \label{tab:properties}
    \small\centering\setlength{\tabcolsep}{5pt}
    \begin{tabular}{cccc}
        \toprule
        Alloy & $\alpha_p$ & $\alpha_p$\, size &  Yield \\
              &  fraction (\%)     & ($\mu\mathrm{m}$) & strength (MPa)
        \\\midrule
        Ti-407 & $41$ & $7$ & $640$ \\
        Ti-64   & $33$ & $14$ & $970$ \\
        \bottomrule
    \end{tabular}
\end{table}

The microtextures of the two products  are shown in \textbf{Fig.~\ref{Microstructure}c-d}, which was the hoop direction in the Ti-64 sample (with the notch in the radial direction). Each show relatively organised macrozones in excess of \SI{1}{\milli\meter} in size. The low magnification EBSD map shown of Ti-407 also reveals some regions where the $\alpha_p$ grains remain incompletely broken up during processing. Uniaxial tensile testing of each sample was performed. Flat, dog-bone shaped samples were used with $\qtyproduct{1.5 x 1.5}{\milli\meter}$ gauge section and a \SI{10}{\milli\meter} extensometer (removal of which resulted in the drop after yielding shown in each curve); it is known that this sample geometry results in lower ductility results due to geometric instability past the uniform elongation limit than typically observed in polished, threaded cylindrical specimens. Nevertheless, broad trends and the yield stress remain undisturbed.

\subsection{Fatigue data}

\begin{figure}[!t]
    \centering
    \includegraphics[width=.9\linewidth]{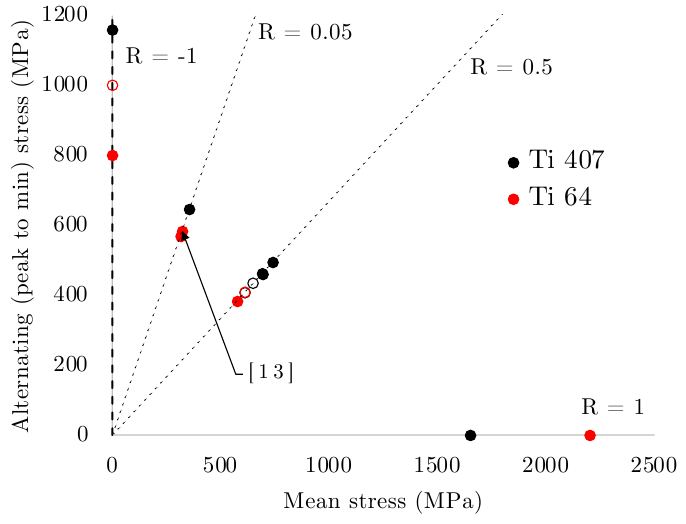}
    \caption{Notched range-mean diagram (for a $10^7$ cycle life), with both the alternating stress $\sigma_\text{max}-\sigma_\text{min}$ and mean stress $\frac{1}{2}(\sigma_\text{max}+\sigma_\text{min})$ expressed at the notch root, \emph{i.e.} with the net section stress multiplied by $K_t=1.92$. One data point is from \citet{gao2025high-r-f53}. Full circles represent step tests, and open circles represent non-step ones.}
    \label{range-mean}
\end{figure}

The range-mean diagram for a $10^7$ cycles-to-run-out fatigue strength from the samples tested is shown in \textbf{Fig.~\ref{range-mean}}. Samples were tested at $R=0.05$ rather than $R=0$ to avoid compression. The $R=1$ testing was done using a notched tensile test at an engineering strain rate $\dot{\varepsilon} = 10^{-4}$; in this case we report the mean stress as the ultimate tensile strength across the notched section multiplied by K$_{\mathrm{t}}$ = 1.92. Remarkably, and despite its lower tensile and notch tensile yield strength, Ti-407 outperforms Ti-64 in notch fatigue (all $R$ except $R=1$). Indeed, Ti-407 displayed a much higher fatigue strength when tested at the application-critical loading ratios of $R=-1$ and $R=0.5$, \textbf{Table~\ref{tab:NHCF}}. At $R=0.05$, the fatigue strength of Ti-64 is 74\% of the yield strength, whereas Ti-407 has a nominal notch fatigue strength at $R=0.5$ that is at least $881/640 = 140\%$ of yield. The peak net section stresses according to an elastic calculation would correspond to $881/1.92=$ \SI{460}{\mega\pascal} in Ti-407 and $720/1.92=$ \SI{375}{\mega\pascal} in Ti-64, which are 70\% and 40\% of yield, respectively. Of course, the notch stress amplification factor $K_t$ is calculated through an elastic analysis and this result implies that some stress relaxation would be expected in the notch root over the course of the test (\SI{31}{\hour} for $10^7$ cycles).  In fact, given the propensity of Ti alloys to cold creep at high fractions of the yield stress \citep{worsnop2022influence-249, kiefer1967investigation-cde, neeraj2000phenomenological-5cb}, especially in grains favourably oriented for slip, it would be expected that notch stress relaxation in at least some grains would always occur in $\alpha$-Ti subjected to loads in excess of $\sim70\%$ of the yield stress. A full summary of the samples tested is presented in Table~\ref{tab:fatigue}. The increased fatigue performance of Ti-407 observed here is consistent with the work of \citet{davey2020fatigue-d47}, in which the authors report high plane HCF strength as a fraction of yield stress.

Another metric of the mean stress sensitivity of a Ti alloy is the extent to which it deviates from a linear (Goodman) relation between alternating and mean stress. As identified for plane HCF testing by \citet{oberwinkler2016anomalous-f89}, highly macrozoned disc forgings of Ti-64 show a negative deviation from the Goodman line, a so-called ``Range-Mean dip'' at elevated mean stresses ($R\sim0.5$)~\cite{Nicholas2006}; this dip is much less apparent in Ti-407.

\begin{table}[b!]
    \centering
    \caption{Notch root fatigue strengths (MPa), produced by interpolating calculated peak stresses (net section $\times 1.92$) from staircase tests, according to \citet{Nicholas2006}. $R=1$ data is (notched tensile sample) UTS $\times 1.92$.}
    \label{tab:NHCF}
    \small\centering\setlength{\tabcolsep}{5pt}
    \begin{tabular}{ccccc}
        \toprule
        Alloy &
        $R = 1$ &
        $R = 0.5$ &
        $R = 0.05$ &
        $R = -1$
        \\
        \midrule
        Ti-407 & 1689 & 926, 881 & 624 & 562 \\
        Ti-64   & 2283 & 720 & 590 & 383 \\
        \bottomrule
    \end{tabular}
\end{table}

\begin{table*}[!t]
\caption{Summary of fatigue testing results with peak stresses. The peak stress at failure reported is $1.92\times$ the net section stress, that is, the nominal notch root stress, neglecting any stress relaxation or plasticity effects. $^*$ data refers to data collected with sample geometry as in \citep{gao2025high-r-f53}.}
\label{tab:fatigue}
\centering
\small
\setlength{\tabcolsep}{4pt}
\begin{tabular*}{\textwidth}{@{\extracolsep{\fill}}ccccccc@{}}
\toprule
& \multicolumn{3}{c}{Ti-407} & \multicolumn{3}{c}{Ti-64} \\
\cmidrule(lr){2-4}\cmidrule(lr){5-7}
\multirow{2}{*}{$R$ ratio}
& Peak stress at & Cycles at failing & \multirow{2}{*}{Step/clean}
& Peak stress at & Cycles at failing & \multirow{2}{*}{Step/clean} \\
& failure (MPa) & step (millions) & & failure (MPa) & step (millions) & \\
\midrule
\multirow{2}{*}{$-1$} & 580 & 3.6 & step & 500 & 3.4 & clean \\
& & & & 400 & 3.1 & step \\
\midrule
\multirow{2}{*}{0.05} & 678 & 1.3 & step & 600 & 6.0 & step \\
& & & & 615 & 2.3 & clean$^{*}$ \\
\midrule
\multirow{5}{*}{0.5}
& 924 & 2.9 & step & 816 & 1.4 & clean \\
& 986 & 0.4 & step & 768 & 0.1 & step \\
& 924 & 4.5 & clean & & & \\
& 864 & 5.0 & clean & & & \\
& 816 & 8.8 & clean & & & \\
\midrule
1 & 1689 & -- & -- & 2283 & -- & -- \\
\bottomrule
\end{tabular*}
\end{table*}

\begin{figure}[t!]
    \centering
    \includegraphics[width=\linewidth]{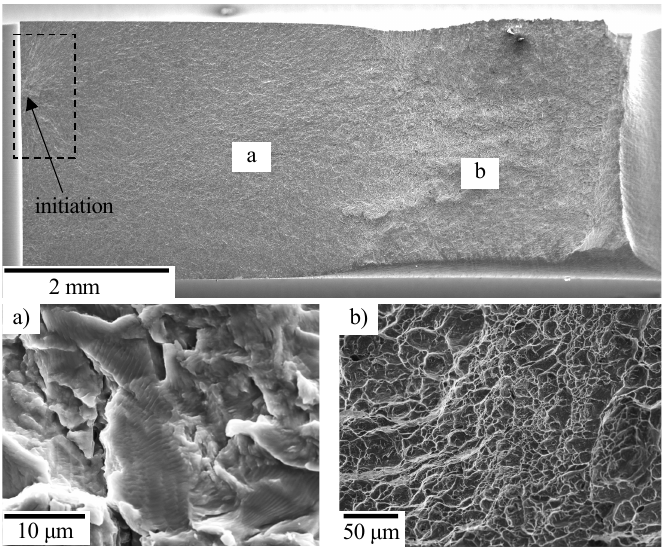}
    \caption{Overview fractography of an \textbf{R=0.5} Ti 407 NHCF sample, with the initiation region at the top left, which develops into a region of striated growth, before finally catastrophically failing in a typical ductile mode.}
    \label{fracto}
\end{figure}

\subsection{Fractography of the Initiating Facets}
\begin{figure}[t!]
    \centering
    \includegraphics[width=\linewidth]{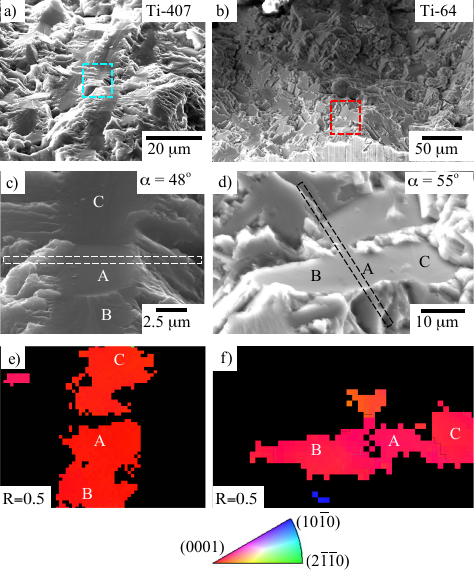}
    \caption{QTF and EBSD of the fracture surfaces of two alloys tested at $R = 0.5$. (a,c,e)~Ti-407, peak notch stress at failure \SI{924}{\mega\pascal} (above the measured yield stress). (b,d,f)~Ti-64, peak notch stress at failure \SI{816}{\mega\pascal}. Both materials initiated on highly inclined ($\SIrange{30}{60}{\degree}$) facets of basal character. Both samples were  from tests at a single load level (not a step test), with lives of 2.9 and 1.4 million cycles in Ti-407 and Ti-64, respectively.}
    \label{QTF}
\end{figure}

Ti-407 and Ti-64 samples tested at $R=0.5$ were therefore examined in greater detail in order to examine the operating deformation mechanisms, \textbf{Figs~\ref{fracto} and~\ref{QTF}}. The general observation of the overview fractography was of initially faceted fatigue crack growth from an initiating region with one or more relatively featureless facets, transitioning to a striated morphology (a) at longer crack lengths and then to a dimpled morphology (b) at a crack length corresponding to final failure, \textbf{Fig~\ref{fracto}}.

The secondary electron (SE) images in \textbf{Fig.~\ref{QTF}a,b} show the initiating facets in $R=0.5$ Ti-407 and Ti-64, respectively. Slightly subsurface initiation, by a few grains or tens of microns, was observed in each instance. Higher-magnification images marked by the blue, dashed box in \textbf{Fig.~\ref{QTF}a} and the red, dashed box in \textbf{Fig.~\ref{QTF}b} are shown in \textbf{Fig.~\ref{QTF}c} and \textbf{Fig.~\ref{QTF}d}, respectively.

From these images, it was determined that the initiating facet in each alloy was equiaxed in nature, surrounded by additional equiaxed $\alpha_p$ grains. The initiating facet and facet field in Ti-64 appear relatively featureless in nature, indicating a lack of plasticity involved in the fracture. In our complementary samples of the low-Al Ti-407, while the initiating facets were themselves obvious, we did not observe such large ``fields of facets". However, caution should be exercised in this regard as imaging parameters such as tilt, working distance and accelerating voltage can have a significant effect on facet surface appearance. As such, subsurface observations should always be made. The surrounding propagating facts all display the characteristic river lines leading back to the initiating facet \citep{bantounas2009effect-947, lee2022impact-554, xu2021influence-b65} labelled as grain `A' in each data set.  QTF~\citep{pilchak2009crystallography-dec, bantounas2009effect-947, sinha2017quantitative-0fd} was then performed on each initiating facet to determine the inclination angle ($\alpha$) of the facet plane normal with the remote loading direction.

The values were then confirmed by ensuring the facet was in an edge-on condition after tilting to the measured $\alpha$ value. The facet plane-normal in the initiating facet was measured to be $\SI{48}{\degree}$ and $\SI{55}{\degree}$ in Ti-407 and Ti-64, indicating that both facets are highly inclined, and therefore close to the plane of maximum shear with respect to the remote loading axis. This is consistent with Ti-64 tested in plane HCF \citep{bantounas2009effect-947}. EBSD was then performed on each fracture surface to determine the crystallographic orientation of the initiating facets. The results are displayed as IPF maps in \textbf{Fig.~\ref{QTF}e/f}. Clearly, the initiating facet in each alloy is from a near-basal orientation ($\SI{19}{\degree}$ and $\SI{18}{\degree}$), and the \textbf{c}-axis is nearly parallel to the facet plane normal, suggesting that the basal planes are subjected to substantial shear stress during loading, consistent, again, with a number of studies on plane HCF tested Ti-64 \citep{bantounas2009effect-947, jha2012characterization-d71, sasaoka2018effects-db1}. In both cases, a chain of three (or more) similarly orientated grains can be observed at the initiation.  As the geometry of the initiating facets in both Ti-407 and Ti-64 appear relatively consistent, this cannot be considered the source of the performance difference between the alloys. As such, TEM lift-outs were performed on the initiating facets in each alloys; the white, dashed line and the black, dashed line in \textbf{Fig.~\ref{QTF}c} and \textbf{Fig.~\ref{QTF}d} demarcate the location of foil excision.

\begin{figure*}[!t]
    \centering
    \includegraphics[width=0.7\textwidth]{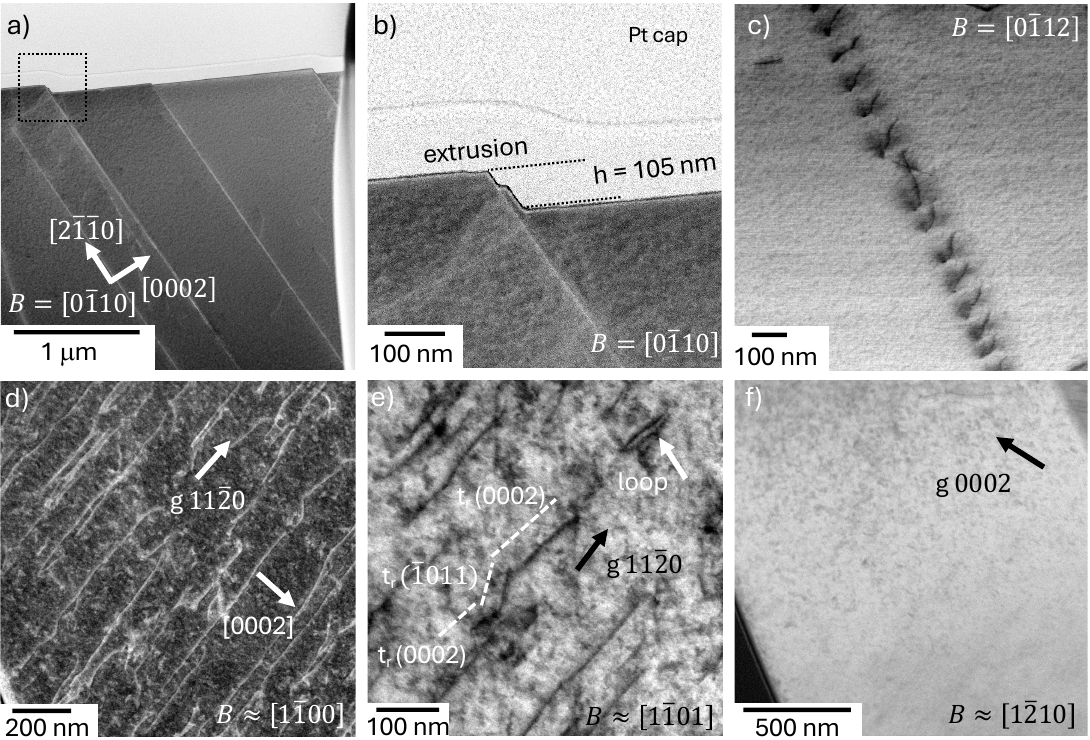}
    \caption{STEM analysis of basal dislocations in uniaxial tensile samples strained to ${\sim}2\%$. \textbf{(a--c) Ti-64:} (a)~Low-magnification LAADF image showing pronounced surface extrusions; (b)~higher-magnification STEM image resolving an average extrusion step height of $49 \pm 23$~nm; (c)~BF image showing planar slip on a single plane. \textbf{(d--f) Ti-407:} (d)~Two-beam LAADF image confirming basal character with the slip plane edge-on; (e)~BF image with the foil tilted towards a $[1\overline{1}01]$ BD, inclining the slip plane by ${\sim}\SI{42}{\degree}$ and revealing a homogeneous distribution of dislocations with double cross-slip and trailing dislocation-loop debris; (f)~companion image highlighting the same homogeneous, non-localised dislocation network.}
    \label{TEM-tensile}
\end{figure*}

\subsection{Substructure of Uniaxial Tensile Tests}

Because the grains surrounding the initiating facet displayed a low SF (Schmid Factor) for prism slip, see \textbf{Fig.~\ref{QTF}e/f}, and one of the neighbouring grains showed basal slip activity, the basal slip system was of particular focus for this study. STEM analysis was performed on uniaxial tensile samples of each alloy deformed to total strains of ${\sim}2\%$, providing insight into the mechanisms of the early stages of plasticity. EBSD and slip trace analysis on the sample surface was then done to locate equiaxed grains that deformed by basal slip, after which TEM samples were excised using the FIB. The results are presented in \textbf{Fig.~\ref{TEM-tensile}}. The low-magnification low-angle annular dark-field (LAADF) image of deformed Ti-64 (\textbf{Fig.~\ref{TEM-tensile}a}) shows pronounced surface extrusions, more clearly resolved in the STEM image (\textbf{Fig.~\ref{TEM-tensile}b}), with an average step height of $49 \pm 23$~nm---implying the passage of at least 166 dislocations on a single plane to produce such extrusions. An example of this planar slip is shown in the BF image (\textbf{Fig.~\ref{TEM-tensile}c}). Such extrusions likely act as stress concentrators that drive failure. This contrasts with the mechanisms observed in Ti-407 (\textbf{Fig.~\ref{TEM-tensile}d--f}). The two-beam LAADF image (\textbf{Fig.~\ref{TEM-tensile}d}) confirms basal character ($(0002)$ normal to the dislocation line direction); however, in this beam direction (BD) the slip plane is edge-on, obscuring the observation of potential slip planarity. Tilting the foil towards a $[1\overline{1}01]$ BD (\textbf{Fig.~\ref{TEM-tensile}e}) inclines the slip plane by ${\sim}\SI{42}{\degree}$, resolving the dislocation configuration. The BF image in \textbf{Fig.~\ref{TEM-tensile}}e shows a homogeneous distribution of dislocations, with double cross-slip and trailing dislocation-loop debris also observed. These observations support the view that low-Al alloys can survive greater notch-root plasticity than high-Al alloys.

Ti-64 will in most scenarios possess short range ordering or nanoscale $\alpha_2$ Ti$_3$Al formation, leading dislocations to travel in pairs and to resist cross slip, producing localisation into slip bands. This is observed in the slip steps observed here, and in stress concentrations at the boundaries between soft-oriented $\alpha_p$ grains and harder-oriented microstructural features, possibly located in a chain or cluster of subgrains inherited from the parent lamellae via twist boundaries as observed here.  In contrast in a low-Al alloy such as Ti-407 that resists twinning (unlike CP Ti) but which also avoids $\alpha_2$, such localisation features do not occur, allowing for greater tolerance of microstructural heterogeneity and thereby, to greater strength capability as a fraction of the yield stress.

Thus, the difference in properties experienced between the two alloys, especially the high stress sustained in the low Al alloy Ti-407 at R=0.5 testing, can be explained by differences in dislocation configurations. This is rationalised through stress concentrations at boundaries. In a scenario in which dislocations are configured on a single plane, the dislocations experience the contribution of pair-wise interactions between the like-signed dislocations. Equilibrium holds that on each of the $in-1$ free dislocations:
\begin{equation}A \sum_{\substack{j=1 \\ j \neq i}}^{n} \frac{1}{x_i - x_j} - \tau = 0, \quad i = 2, \dots, n,\end{equation}
where
\begin{equation}A \equiv \frac{Gb}{2\pi(1 - \nu)}.\end{equation}
Eshelby et al. showed that the solution to such an equation results in the leading dislocation experiencing a local force of $F_{\text{tip}} = n b \tau$, and therefore shear stress of $\tau_{\text{tip}} = n \tau$ \citep{hirth1982theory, eshelby1951equilibrium-xli}. The stress experienced on the leading dislocation scales linearly with the number of dislocations within an array, thus, resulting in a much higher local stress due to the configuration observed in Ti-64 compared with Ti-407, see \textbf{Fig.~\ref{TEM-tensile}}. As such, the boundary in which the locked dislocation meets; here we assume geometric incompatibility between slip systems of the two grains, consistent with observations made in this study at the initiating facet boundary, and additional experimental~\citep{joseph2018dislocation-544, joseph2020role-5bd} and theoretical studies~\citep{zheng2016discrete-b2f}, must be able to withstand this amplified stress. The grain boundaries of equivalent character should be the same in each alloy. This would suggest, then, that the linear scaling of stress associated with \textit{n} dislocations is chiefly responsible for an alloy's ability to withstand increased stress at mid-R testing in NHCF. Interestingly, an earlier study on Ti-407 \citep{kloenne2020interface-a1f} suggests additional local plastic mechanisms may occur at boundaries, perhaps providing alternative modes of deformation, though, such mechanisms have not been probed for in fatigue.

We now turn to the dislocations actually observed in the initiating facets of the fatigue tested material.

\begin{figure}[!t]
    \centering
    \includegraphics[width=\linewidth]{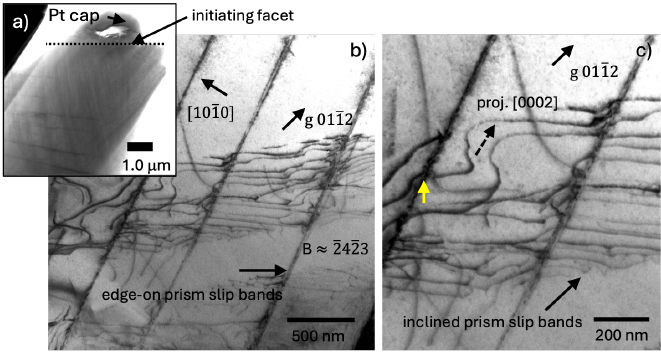}
    \caption{An overview STEM BF of the initiating facet \textbf{Fig.~\ref{QTF}d} in (a) showing intense dislocation density. In (b) a 2-beam BF image is shown, with a prismatic slip plane edge-on. A higher-magnification 2-beam BF image in (c) shows an additional prismatic slip plane, this time inclined, present. The yellow arrow denotes an intersection of the two slip planes.}
    \label{64-facet-tem}
\end{figure}

\begin{figure}[!t]
    \centering
    \includegraphics[height=186mm]{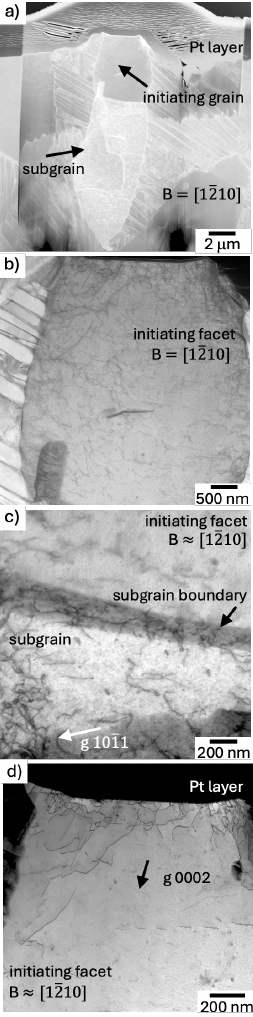}
    \caption{STEM analysis of the initiating facet in \textbf{R=0.5} tested Ti-407. In (a) an on-zone STEM LAADF image shows the overall microstructural environment and substructure of the initiating facet. The on-zone BF image in (b) shows more detail about the many dislocations present within the initiating facet. The nature of slip transmission between the initiating grain and the neighbouring sub-grain is shown as a 2-beam BF image in (c). A high density of $\langle c+a \rangle$ dislocations were observed near the facet surface, shown in the 2-beam BF image in (d).}
    \label{407-facet-tem1}
\end{figure}

\begin{figure*}[t!]
    \centering
    \includegraphics[width=\textwidth]{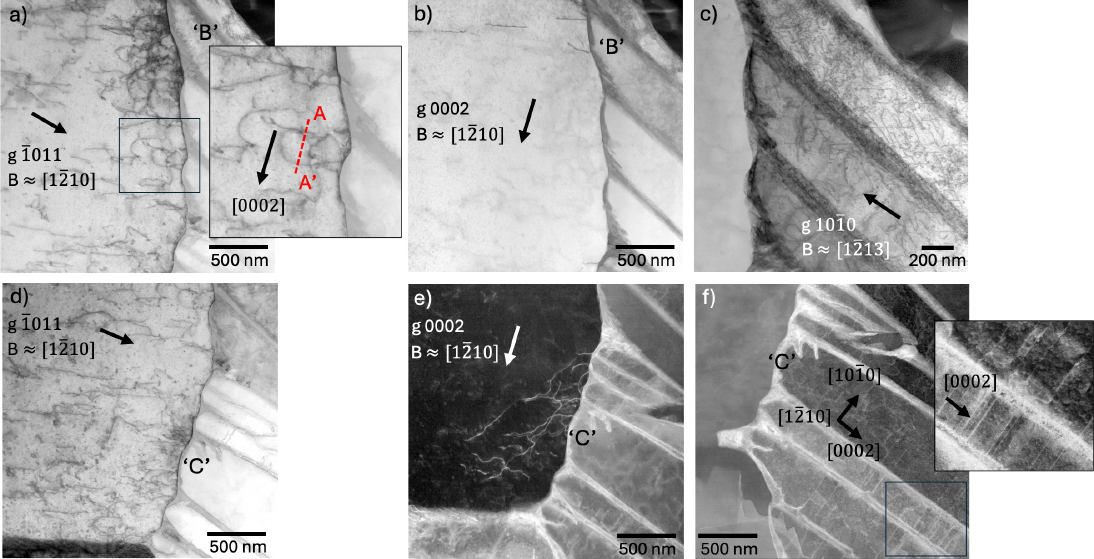}
    \caption{STEM analysis probing the effect of slip transmission between the initiating facet in the Ti-407 sample and neighbouring $\alpha$ colonies in Figure~\ref{407-facet-tem1}a. The 2-beam BF image in (a) shows significant $\langle a\rangle$ dislocations within the facet, along with a higher density at the equiaxed $\alpha$ and $\alpha$ colony boundary. The inset of (a) shows the region in which \textbf{$\pm$g} analysis confirmed the segments belonged to the same loop, thereby demonstrating that they are prismatic dislocations. The 2-beam BF image in (b) confirms that the dislocations are of $\langle a\rangle$ character, and that no $\langle c+a\rangle$ dislocations were present near boundary `B' . The 2-beam image in (c) shows a high density of dislocations in the neighbouring colony, with little evidence of direct slip transmission between the two grains. An additional boundary, `C', is shown in the 2-beam image of (d). The 2-beam DF image in (e) displays the presence of $\langle c+a\rangle$ dislocations at  `C', whilst the DF image in (f) shows the presence of basal dislocations in the neighbouring colony. Again, no evidence of direct slip transmission between the grains was observed.}
    \label{407-facet-tem2}
\end{figure*}

\subsection{Substructure of Initiating Facets}

A combination of S/TEM was used to analyse the remanent dislocation structure in the initiating facet in each alloy. Firstly analysed was Ti-64, in which a STEM BF image in \textbf{Fig.~\ref{64-facet-tem}a} provides an overview of the substructure involved in the initiating facet. The image in this case is in a random, many-beam condition, highlighting the high dislocation density present. This is somewhat surprising given the relatively featureless facet observed in \textbf{Fig.~\ref{QTF}d}. However, this can be rationalised considering the relative stress experienced at the notch-root (~816 MPa) and the highly favourable orientation of the initiating facet grain (\textbf{Fig.~\ref{64-facet-tem}f}). More interesting, though, is that the there appears to be two independent slip systems active in this grain. Indeed, in \textbf{Fig.~\ref{64-facet-tem}b}, which shows a 2-beam BF TEM image, two unique slips systems were observed. The first one was determined to be prismatic in character; see the fact that it is edge-on with a $[10\overline{1}0]$ normal vector. \textbf{Fig.~\ref{64-facet-tem}c} shows a higher magnification 2-beam BF TEM image of the secondary slip system, which is inclined. However, in this case, both the screw and edge segments can be seen, likely the result of the dislocations being pinned by the other prismatic slip system, potentially creating a jog: see the yellow arrow in \textbf{Fig.~\ref{64-facet-tem}c}. It can be seen here that the projected $[0002]$ vector is nearly parallel to the projected edge segment; this suggests that the slip system is another unique prismatic slip system. In both cases the dislocations appear to be planar in morphology. As previously mentioned, the inclined prismatic system appears to have strongly interacted with the edge-on prismatic system, evidenced by the pinning points marked by the yellow arrow in \textbf{Fig.~\ref{64-facet-tem}c}. Therefore, it appears as though the edge-on system nucleated first, thus should be considered the primary system. The additional prismatic system then appears to have nucleated from the first set of prismatic slip bands, with the bowing of the secondary system in between the primary systems due to interaction and pinning at the interaction sites. The observation of prismatic slip in an initiating facet that was highly inclined and basal in orientation might be considered somewhat surprising, however, the stress field ahead of the notch in these tests is likely highly complex. Therefore, utilising a simple geometric relationship between the remote loading direction and the facet plane normal should be considered insufficient. However, it is interesting to note that the fracture plane does not equate to the dominant slip plane, suggesting that local environments, such as neighbouring grain crystallographic orientations, may promote fracture on another plane.

A complementary analysis of the initiating facet in Ti-407 can be seen in \textbf{Fig.~\ref{407-facet-tem1}}. An overview of the substructure is presented as an on-zone (B=$[11\overline{2}0]$) STEM low angle annular dark field (LAADF) image in \textbf{Fig.~\ref{407-facet-tem1}a}; LAADF imaging was used as a method to show Bragg contrast, thus highlighting any dislocations present. Imaging along $[11\overline{2}0]$ would result in all dislocations being visible. More detail about the substructure within the initiating facet can be seen in the higher magnification on-zone STEM BF image in \textbf{Fig.~\ref{407-facet-tem1}b}. A very high density of dislocations were observed in both the initiating facet and the neighbouring equiaxed $\alpha$ grain, consistent with the results in Ti-64, \textbf{Fig.~\ref{64-facet-tem}}. Additional analysis of the dislocations at the subgrain boundary between the two $\alpha$ grains is shown in the 2-beam BF STEM image displayed in \textbf{Fig.~\ref{407-facet-tem1}c}. Diffraction pattern analysis revealed only a small misorientation between the two grains, suggesting a subgrain relationship between the two. Furthermore, there seems to be easy slip transmission between the two, evidence of the nearly 1:1 correspondence of dislocations on either side of the subgrain boundary. Whilst there does appear to be a small build up of dislocations at the boundary, transmission between the two grains is likely to be easy given the small misorientation, and therefore, favourable alignment of slip systems. Further inspection revealed the presence of two dislocation types within the initiating facet; this is evidenced by the different projected line directions observed in \textbf{Fig.~\ref{407-facet-tem1}b}. The image in \textbf{Fig.~\ref{407-facet-tem1}d} is a 2-beam BF STEM image formed with the $[0002]$ \textbf{g}-vector. This renders all dislocations without a \textbf{c}-component (ie, the fourth index of the Burghers vector \textbf{b}) invisible; satisfying the \textbf{g.b} criterion: \[[0002] \cdot \langle11\bar{2}0\rangle = 0\]
Thus, the dislocations present in \textbf{Fig.~\ref{407-facet-tem1}d} were determined to be of $\langle c+a\rangle$ type. The dislocations appear to be relatively concentrated near the surface, thus suggesting that the dislocations were formed due to the fracture associated with the facet.

Whilst there seems to be easy slip transmission between the two equiaxed $\alpha$ grains, further analysis was done on the neighbouring transformed $\beta$ grains, with the results shown in \textbf{Fig.~\ref{407-facet-tem2}b}. Moreover, the nature of the $\langle a\rangle$ dislocations present in the initiating facet were probed in greater detail; see \textbf{Fig.~\ref{407-facet-tem2}a} in which there are many dislocations visible using the $[\overline{1}011]$ \textbf{g}-vector, whilst in  \textbf{Fig.~\ref{407-facet-tem2}b} the same dislocations are invisible with an operative $[0002]$ \textbf{g}-vector. Interestingly, there appears to be a significant number of dislocations present near the boundary between the initiating facet and neighbouring transformed $\beta$ grain. Indeed, there can be seen a number of dislocations bowing from the interface, offering insight into both their edge and screw character. One example of this type of dislocation loop is shown in greater detail; see the inset image region marked by the black box in \textbf{Fig.~\ref{407-facet-tem2}a}. When imaged with \textbf{g}=$\pm[\overline{1}011]$, the images of equivalent locations of the loop, an example being indicated by the red, dashed line in the figure, move in opposite directions, and hence are of opposite sign. This is consistent with the segments being from opposite sides of the same loop. From this, it can be seen that the edge line direction is nearly parallel to the $[0002]$ direction; this, then, means that the slip plane associated with these dislocations is the prism plane. The high density of $\langle a\rangle$ prismatic dislocations present in the initiating facet is consistent with the observations made in Ti-64 (\textbf{Fig.~\ref{64-facet-tem}}), again, noting that the fracture plane (\textbf{\ref{QTF}e} and primary slip plane are not the same. A 2-beam BF image of one of the neighbouring colonies can be seen in \textbf{Fig.~\ref{407-facet-tem2}c}. A high density of dislocations was observed in this colony, with very little evidence of direct slip transmission between the grains. Indeed, when viewing region `B', marked as consistent locations in \textbf{Fig.~\ref{407-facet-tem2}a-b}, a build-up of dislocations at the boundary can be seen. This suggests that the boundary acted as a source for dislocations and also that there seems to be an increased stress experienced at the grain boundary. This is likely due to the lack of slip transmission \citep{britton2012stress-e43}.

The nature of slip transmission, or lack thereof, was explored in more detail at a different boundary in the initiating facet, location `C' in the microstructure. Again, this boundary exists between the equiaxed facet and an $\alpha$ colony. A high density of dislocations in the facet were also seen here, shown in the on-zone STEM image in \textbf{Fig.~\ref{407-facet-tem2}d}. Interestingly, whilst many of these dislocations were determined to be $\langle a\rangle$ prismatic, near region `C' a second type of dislocation can be seen. This is shown more clearly in the 2-beam DF image of \textbf{Fig.~\ref{407-facet-tem2}e}, in which numerous $\langle c+a\rangle$ dislocations can be seen at the boundary between the initiating facet and the neighbouring $\alpha$ colony. The highly localised nature of these dislocations suggests that they are the result of interaction between the two grains.

In \textbf{Fig.~\ref{407-facet-tem2}f}, a STEM image in which the neighbouring colony is on-zone (B=$[1\overline{2}10]$) is presented. A number of dislocations can be discerned, mainly consisting of a single slip system and, given the edge-on nature of these dislocations, it was determined that these dislocations were of basal character. This is exhibited more clearly in inset of \textbf{Fig.~\ref{407-facet-tem2}f}; see that the $[0002]$ vector is normal to the dislocations, suggesting that the slip plane is the basal plane. Again, no evidence of direct slip transmission was observed. This implies that the nucleation of the $\langle c+a\rangle$ dislocations were the result of increased stress at the boundary due to lack of slip transmission. As the critical resolved shear stress for $\langle c+a\rangle$  slip is much higher than that of $\langle a \rangle$ slip \citep{gong2009anisotropy-plastic, ding2014ca-dislocations, williams2002deformation-behavior}, a significant local stress at the boundary must be present. Interestingly, whilst $\langle c+a\rangle$ dislocations were observed at boundary `C', potentially providing relief to the increased local stress experienced at the boundary, a stark lack of $\langle c+a\rangle$ dislocations were observed at boundary `B'. As such, no alleviation of increased stress, due to the lack of slip transmission, at the this boundary was evidenced. It is suggested, then, that the increased stress experienced at the boundary of the initiating facet and neighbouring grains, due to dissimilar orientations and therefore lack of slip transmission, drove facet initiation in the equiaxed grain.

Whilst TEM evidence is important for providing insight into the nature of the dislocations reactions and mechanisms at and surrounding the initiating facet, it relies on a highly local observation; here, we only observe the interaction between a few of the closest neighbouring grains of the facet. To gain further insight into the effect of the surrounding environment on the initiating facet, 3D EBSD serial sectioning was performed on a volume surrounding the facet.

\subsection{3D EBSD}

\begin{figure}[t!]
    \centering\includegraphics[height=193mm]{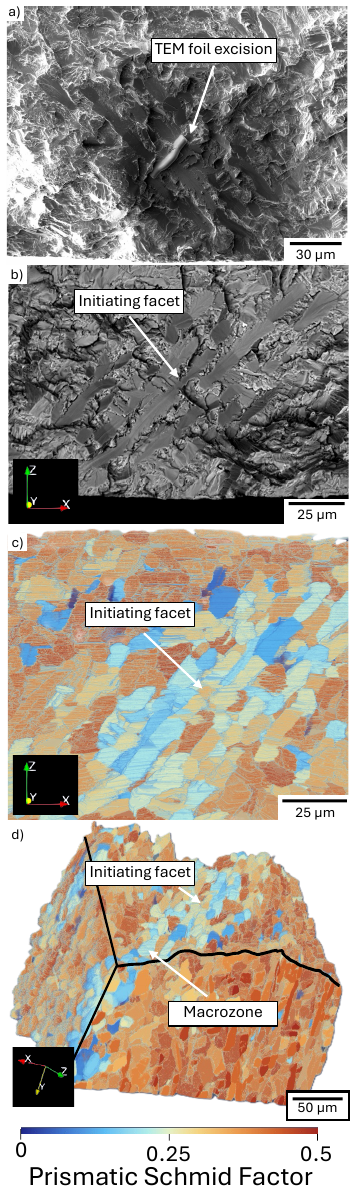}
    \caption{(a) and (b) show the opposing faces of the same fracture surface in a Ti-407 $R=0.5$ sample. (a) shows the TEM foil excision site, and (b) shows the centre mark of the \qtyproduct{250 x 200 x 127}{\micro\metre} volume reconstructed by 3D EBSD. (c) and (d) highlight the macrozone by mapping the prismatic Schmid factor with respect to Y which is the far field loading direction.}
    \label{fig:3DEBSD}
\end{figure}
From the opposing fracture surface examined in \textbf{Fig.~\ref{QTF}a}; a R=0.5 Ti 407 sample, 3D EBSD was employed to characterise the crystallographic environment of the fracture surface opposite the surface from which the TEM sample was extracted \textbf{Fig.~\ref{fig:3DEBSD}a}. An SE image of the initiating facet from the 3D EBSD reconstructed half the fatigue sample is shown in \textbf{Fig.~\ref{fig:3DEBSD}b}. The facet and the surrounding environment are consistent with the results shown in \textbf{Fig.~\ref{QTF}a/c}. In \textbf{Fig.~\ref{fig:3DEBSD}b-d}, the relative coordinate system is shown for each image to provide context into viewing frame. In \textbf{Fig.~\ref{fig:3DEBSD}b}, the fracture surface was imaged at 0 degrees tilt, with the \textit{y}-axis parallel to the remote loading direction and the \textit{z}-axis parallel to the slicing direction. Thus, as the remote loading direction was known, the prismatic SF was calculated for each grain. It should be noted that caution was exercised when using the SF for analysis, as the SF does not consider local stresses due to boundary condition imposed constraints and, more importantly, the SF calculation here assumes uniaxial loading. In reality, the stress state ahead of the notch in the fatigue samples will be highly complex and likely to evolve over the course of a fatigue test due to localised yield~\citep{lanning1999influence-c25, lanning2005use-a1e}, thus rendering the SF calculation assuming uniaxial loading overly simplistic. Therefore, these maps should not be considered as a representation of the active slip systems in each grain.
Indeed, it was already demonstrated that, whilst a highly inclined basal oriented initiating facet was observed in both Ti-64 and Ti-407 (\textbf{Fig.~\ref{QTF}}), substructure analysis revealed that both facets actually deformed by prismatic slip (\textbf{Figs.~\ref{64-facet-tem}-\ref{407-facet-tem1}}). However, the SF analysis can serve as a proxy for relative orientations; grains of similar orientations will have similar SFs for prismatic slip, whilst grains of very different orientations will have very different SFs for prismatic slip. This is exemplified in \textbf{Fig.~\ref{fig:3DEBSD}d}, in which the initiating facet is shown in the context of its neighbours when viewed in an orientation with a \textit{z}-component. Another example of the initiating facet and its neighbouring grains is shown in \textbf{Fig.~\ref{fig:3DEBSD}c}, this time viewed parallel to the remote loading (\textit{y}) direction. From these figures it is clear that the initiating facet is of an orientation consistent with a high SF for prismatic slip. Interestingly, though, is that the grains surrounding the initiating facet are consistent with orientations associated with a very low SF for prismatic slip; this implies that the facet is surrounded by grains of dissimilar orientations. Given the dissimilar orientations, coupled with the fact that such orientations are associated with a low SF for prismatic slip, it can be considered that the initiating facet actually lies within a (hard-oriented) macrozone. That is, in the present case a `soft' grain was deformed, unable to shed strain into the surrounding `hard' macrozone.  Although the initiation is different, the overall effect is consistent with initiation associated with dwell, low cycle, and plane high cycle fatigue. As demonstrated by~\citet{gao2025high-r-f53}, macrozones are therefore implicated in notch fatigue initiation and are a limiting factor in $\alpha/\beta$ titanium alloys tested in many fatigue regimes \citet{liu2021mechanistic-551, biavant2002local-5ad}.

\section{Conclusions}
The notched mid-R fatigue performance of bimodal Ti-64 and Ti-407 have been examined and the initiating feature orientations and underlying dislocation mechanisms examined. The following conclusions are drawn;

1. Ti-407 could sustain nominal notch root stresses at R=0.5 (in excess of \SI{880}{\mega\pascal}) that exceeded the alloy yield stress by a substantial margin, and exceeded those that Ti-64 could sustain (\SI{720}{\mega\pascal}), despite the higher strength of Ti-64 (970 vs \SI{640}{\mega\pascal}).

2. In a tensile test, in Ti-64 the dislocations were observed to localise into slip bands, giving rise to slip steps at the surface (and therefore to strain localisation and pile ups at grain boundaries), presumably due to the presence of short range order and/or $\alpha_2$ formation. In contrast, such localisation is not observed in Ti-407, which shows a much more homogeneous distribution of pri$\langle a\rangle$ dislocations.

3. In both cases, initiation occurred in highly inclined (30-\SI{60}{\degree}) primary $\alpha$ facets, in a chain of similarly oriented primary $\alpha$ grains. The underlying dislocation structures in the initiating grains showed multiple prism slip bands in Ti-64, in contrast to more homogeneous slip in Ti-407.

4. In the Ti-407 sample, initiation was associated with an isolated `soft' grain, well oriented for $\langle a \rangle$ slip, surrounded by a hard macrozone. Whilst this is not always obvious when sectioning and doing EBSD on a single plane, or polishing back and doing EBSD near-perpendicular to the fracture plane, serial sectioning EBSD enabled this feature to be observed readily.

5. 3D-EBSD is an exceptionally useful tool for understanding the microstructural environment of the initiating grain in a fracture surface.

\section*{Acknowledgements}
This study was supported by Rolls-Royce plc., The Royal Society (Tata University Research Fellowship URF/\allowbreak{}R1/\allowbreak{}201318 and Royal Society Enhancement Award RF/\allowbreak{}ERE/\allowbreak{}210200EM1), ERC (CoG DISCO grant 101171966), EPSRC (EP/\allowbreak{}V007661/\allowbreak{}1, the Centre for Doctoral Training in the Advanced Characterisation of Materials (CDT-ACM) EP/\allowbreak{}S023259/\allowbreak{}1) and InnovateUK (BETA - Building Engineering capability in Titanium Alloys 10052028). This work was supported by the Henry Royce Institute for Advanced Materials, funded through EPSRC grants EP/\allowbreak{}R00661X/\allowbreak{}1, EP/\allowbreak{}S019367/\allowbreak{}1, EP/\allowbreak{}P025021/\allowbreak{}1 and EP/\allowbreak{}P025498/\allowbreak{}1.

\renewcommand{\bibfont}{\fontsize{8}{9.2}\selectfont}
\setlength{\bibsep}{0pt}
\bibliographystyle{elsarticle-num-condensed-names}
\bibliography{references}

\end{document}